\documentclass[aps,prl,reprint,superscriptaddress,amsmath,amssymb,nofootinbib,longbibliography,floatfix]{revtex4-2}
\usepackage{graphicx}
\usepackage{microtype}
\usepackage{hyperref}
\usepackage{color}
\usepackage{orcidlink} 

\ifdefined\DeclareUnicodeCharacter
\DeclareUnicodeCharacter{039B}{\ensuremath{\Lambda}}
\DeclareUnicodeCharacter{03BC}{\ensuremath{\mu}}
\fi

\definecolor{orange}{rgb}{1,0.5,0}

\newif\ifshowrevisions
\showrevisionstrue

\newcommand{\Msun}{\mathrm{M}_{\odot}}
\newcommand{\dd}{\mathrm{d}}
\let\originaldotbelow\d
\renewcommand{\d}{\TextOrMath{\originaldotbelow}{\dd}}
\newcommand{\fH}{f_{\mathrm{H}}}

\begin{document}

\title{Seeding the First Galaxies through Primordial Black Hole Clustering}

\author{Wei-Xiang Feng\,\orcidlink{0000-0002-9048-2992}}
\email{wxfeng@mail.tsinghua.edu.cn}
\affiliation{Department of Physics and Astronomy, York University, Toronto, ON M3J 1P3, Canada}
\affiliation{Arthur B. McDonald Canadian Astroparticle Physics Research Institute, Queen's University, Kingston, ON K7L 3N6, Canada}
\affiliation{Department of Physics, Tsinghua University, Beijing 100084, China}

\author{Florian K\"uhnel\,\orcidlink{0000-0002-1528-1920}}
\email{florian.kuehnel@physik.uni-muenchen.de}
\affiliation{Arnold Sommerfeld Center, Ludwig-Maximilians-Universit{\"a}t, Theresienstr.~37, 80333 M{\"u}nchen, Germany}
\affiliation{Fakult{\"a}t Physik, Technische Universit{\"a}t Dortmund, August-Schmidt-Str.~4, 44221 Dortmund, Germany}

\begin{abstract}	
	We study an effective mechanism by which stellar-mass primordial black holes (PBHs) assemble into massive seeds for the first galaxies, which naturally avoids the cosmic microwave background $\mu$-distortion constraints associated with forming massive PBHs directly. Energy loss to the surrounding dark matter draws the PBHs towards the halo centre, where they form a dense cluster and can merge into a larger black hole. Our model shows how gas cooling accelerates this process, allowing massive seeds to form within tens of millions of years under favourable conditions. Subsequent accretion can grow these seeds into the massive early black holes revealed by the {\it James Webb Space Telescope}, connecting a population of small primordial objects with the emergence of the first galactic nuclei.
	\vspace{3mm}
\end{abstract}

\maketitle

\paragraph*{Introduction.---}The formation of supermassive black holes (SMBHs) and the emergence of the first galaxies are closely connected. Observations with the {\it James Webb Space Telescope} (JWST), complemented by X-ray measurements, indicate that massive black holes were already present within the first $500\,{\rm Myr}$, sometimes with masses comparable to the stellar mass of their hosts~\cite{Bogdan:2023ilu}. In at least one Little Red Dot (LRD), the black hole may even outweigh the stars~\cite{JuodzbalisQSO1_2026}. How did the black hole acquire so much mass so early?

Primordial black holes (PBHs) could supply these seeds, as well as some or all of the dark matter (see Refs.~\cite{Carr:2016drx,Carr:2020xqk,Escriva:2022duf} for reviews). There is, however, a difficulty in forming very massive PBHs directly from nearly Gau{\ss}ian fluctuations. The associated acoustic perturbations dissipate and heat the photon bath, giving rise to a $\mu$-distortion of the cosmic microwave background (CMB)~\cite{Nakama:2017xvq, Sharma:2024img}. Assembling a massive seed later from smaller PBHs naturally avoids these constraints on direct formation, since no enhanced primordial power is required on the associated mass scale.\footnote{If primordial non-Gau{\ss}ianity is large enough, more massive PBHs can form directly without violating the $\mu$-distortion bounds and subsequently grow by accretion to seed LRDs~\cite{Balaji:2026uey}.}

We consider a subdominant population of heavy PBHs in haloes dominated by a much lighter dark matter component, possibly itself consisting of asteroid-mass PBHs. The heavy PBHs lose orbital energy to the lighter component through dynamical friction~\cite{Chandrasekhar:1943ys} and sink towards the halo centre, where they can form a self-gravitating cluster~\cite{Breen:2013vla}. Such clusters can form even in haloes that grew from Poisson fluctuations in an initially unclustered PBH population~\cite{Stasenko:2023zmf, Stasenko:2024pzd}. If the cluster is sufficiently compact and retains the merger remnants, successive mergers can build up a massive black hole. Cooling gas can accelerate contraction, while an enhanced initial PBH density increases the available reservoir. The seed mass and formation time thus depend on the environment in which assembly takes place.

Gas-assisted calculations have shown to produce seeds of $10^{4}\textup{--}10^{5}\Msun$ in initially PBH-rich haloes~\cite{Ziparo:2024nwh}, while dense-cluster studies have investigated runaway mergers~\cite{Zhang:2025tgm,Zhang:2026vjk}. \mbox{Kashlinsky {\it et al.}}~\cite{Kashlinsky:2026lci} have recently investigated the accumulation of massive PBHs through dynamical friction in the centres of early haloes. Here we develop an analytic energy-transfer model for an initially mixed heavy and light component, linking the collected PBH mass, cluster radius and assembly time. These quantities are closely related to the halo concentration, PBH abundance and baryonic gas at the halo centre. Accounting for the time required to assemble the seed, we then determine the subsequent growth needed to reach the high-redshift black hole masses inferred from JWST observations.
\vspace{2mm}

\paragraph*{Energy-Transfer Modelling.---}
We assume that the host halo initially follows a Navarro--Frenk--White (NFW) profile~\cite{Navarro:1996gj}. Writing $x = r/r_{\mathrm{s}}$, we have
\begin{equation}
	\rho_{\mathrm{NFW}}(r)
		=
			\frac{\rho_{\mathrm{s}}}{x(1 + x)^{2}}\,,\quad
	M({<}r)
		=
			M_{0}f(x)\,,
	\label{eq:nfw}
\end{equation}
where $M_{0} = 4\pi\rho_{\mathrm{s}}r_{\mathrm{s}}^{3}$ and $f(x) = \ln(1 + x) - x/(1 + x)$. The scale density and radius
\begin{align}
	\rho_{\mathrm{s}}
		=
			\frac{200\,\rho_{\mathrm{c}}(z)\,c_{200}^{3}}{3\,f(c_{200})}\,,\quad
	r_{\mathrm{s}}
		=
			\left(
				\frac{3\,M_{200}}{800\pi\,c_{200}^{3}\,\rho_{\mathrm{c}}(z)}
			\right)^{1/3}
\end{align}
depend on the halo formation redshift $z$ through the critical density
\begin{align}
	\rho_{\mathrm{c}}(z)
		=
			\frac{3H_{0}^{2}}{8\pi G}
			\left[
				\Omega_{\mathrm{M}}(1 + z)^{3} + \Omega_{\Lambda}
			\right],
\end{align}
where $M_{200} = M_{0}f(c_{200})$ is the mass within $r_{200}$ and $c_{200} = r_{200}/r_{\mathrm{s}}$ is the concentration. We adopt $H_{0} = 67.6\,{\rm km/s/Mpc}$, $\Omega_{\mathrm{M}} = 0.312$ and $\Omega_{\Lambda} = 0.688$~\cite{Planck:2018vyg}.

Let $\fH$ be the fraction of the local dark matter density in heavy PBHs, so that $\rho_{\mathrm{H}} = \fH\,\rho_{\mathrm{NFW}}$ and $\rho_{\mathrm{L}} = (1 - \fH)\rho_{\mathrm{NFW}}$. If the two components are initially well mixed, $\fH = \bar{f}_{\mathrm{H}} = f_{\mathrm{PBH}}$. Primordial clustering may give a larger value of $\fH$ near the halo centre.

Two density profiles enter the calculation. The halo profile determines how rapidly the PBHs sink. A steep cusp contains more mass near the centre, whereas a constant-density core can stall the inspiral~\cite{Read:2006fq, Petts2016}. The sinking PBHs can flatten the cusp by heating the surrounding dark matter, as found in simulations of low-mass dwarf galaxies~\cite{Boldrini:2019isx}. The density profile of the cluster determines its binding energy. For $\rho_{\mathrm{cl}} \propto r^{-\alpha}$ truncated at $r_{\mathrm{vir}}$, we have $K_{\mathrm{cl}} = \kappa_{\alpha}GM_{\mathrm{cl}}^{2}/(2r_{\mathrm{vir}})$, where $\kappa_{\alpha} = (3 - \alpha)/(5 - 2\alpha)$ for $\alpha < 5/2$. Thus $\kappa_{\alpha} = 3/5$ for a uniform cluster and $1$ for an isothermal one. For $\alpha \geq 5/2$ the binding energy diverges at the origin unless the profile flattens there. The size of any core also affects the encounter rate. Collisionally relaxed cusps around an existing hole and adiabatic spikes describe later stages~\cite{Bahcall:1976aa, Gondolo:1999ef, Feng:2024obn}

Let $r_{\rm cl}$ enclose the heavy PBHs selected by the available sinking time. If the two components are initially well mixed and a fraction $\epsilon_{\mathrm{cl}}$ of the mass in these PBHs remains bound, the cluster mass is
\begin{equation}
	M_{\mathrm{cl}}
		=
			\epsilon_{\mathrm{cl}}f_{\mathrm{PBH}}M_{0}f(x_{\mathrm{cl}})\,,\qquad
	x_{\mathrm{cl}}
		=
			r_{\mathrm{cl}}/r_{\mathrm{s}}\,.
	\label{eq:mass}
\end{equation}
The internal density profile of the cluster does not enter Eq.~\eqref{eq:mass}. It does, however, enter our estimate of the cluster radius. The binding energy of the initial mixture within $r_{\mathrm{cl}}$ is $K_{\mathrm{NFW}}({<}r_{\mathrm{cl}}) = GM_{0}^{2}g(x_{\mathrm{cl}})/(2r_{\mathrm{s}})$, where $g(x) = 1/2 - \ln(1 + x)/(1 + x) - [2(1 + x)^{2}]^{-1}$. We write the energy lost by the sinking PBHs as $\Delta E_{\mathrm{sink}} = \eta K_{\mathrm{NFW}}({<}r_{\mathrm{cl}})$. For a compact, self-gravitating cluster we equate this energy to the final binding energy, $\kappa_{\alpha}GM_{\mathrm{cl}}^{2}/(2r_{\mathrm{vir}}) = \Delta E_{\mathrm{sink}}$, whence
\begin{equation}
	r_{\mathrm{vir}}
		\simeq
			\frac{\kappa_{\alpha}}{\eta}
			\epsilon_{\mathrm{cl}}^{2}f_{\mathrm{PBH}}^{2}r_{\mathrm{s}}
			\frac{f^{2}(x_{\mathrm{cl}})}{g(x_{\mathrm{cl}})}\,.
	\label{eq:radius}
\end{equation}
Well inside $r_{\mathrm{s}}$, we have $f(x) \simeq x^{2}/2$ and $g(x) \simeq x^{3}/6$, so that $r_{\mathrm{vir}} \simeq ( 3\kappa_{\alpha}/2\eta )\epsilon_{\mathrm{cl}}^{2}f_{\mathrm{PBH}}^{2}r_{\mathrm{cl}}$. Thus even PBHs drawn from a rather extended region can form a compact cluster if their initial mass fraction is small and the lighter component can absorb enough energy. In the absence of gas we take $\eta \lesssim 1$. For simplicity we assume an isothermal cluster and complete retention, so that $\kappa_{\alpha} = \epsilon_{\mathrm{cl}} = 1$.
\vspace{2mm}

\begin{figure}[tbp]
	\includegraphics[width=\columnwidth]{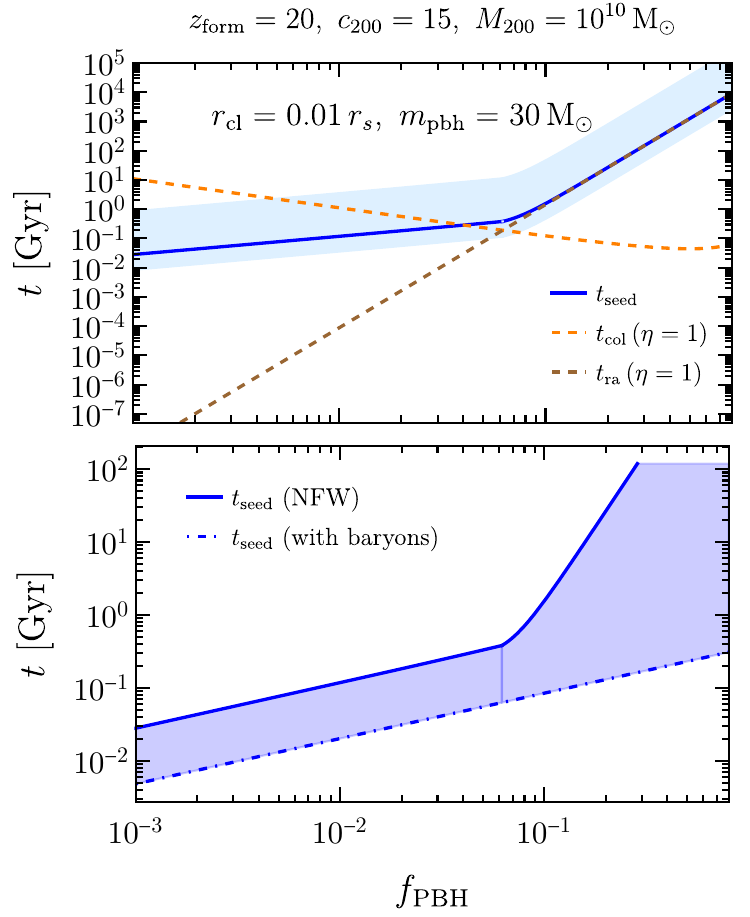}
	\caption{Seeding time as a function of the heavy PBH fraction for $r_{\mathrm{cl}} = 0.01\,r_{\mathrm{s}}$ in a $10^{10}\,\Msun$ NFW halo with $c_{200} = 15$ and $z_{\mathrm{form}} = 20$. In the upper panel the blue curve gives $t_{\mathrm{seed}} = t_{\mathrm{col}} + t_{\mathrm{ra}}$ for $m_{\mathrm{PBH}} = 30\,\Msun$. The light blue band spans $m_{\mathrm{PBH}} = 1\textup{--}10^{2}\,\Msun$. The dashed curves give $t_{\mathrm{col}}$ (orange) and $t_{\mathrm{ra}}$ (brown) for $\eta = 1$. The lower panel repeats the solid curve for comparison. The dot-dashed curve includes gas with $\rho_{\mathrm{b}}(r) = \rho_{\mathrm{b,s}}\,(r/r_{\mathrm{s}})^{-12/5}$ and $\rho_{\mathrm{b,s}}/\rho_{\mathrm{s}} = 0.06$.}
	\label{fig:timescales}
\end{figure}

\paragraph*{The Seeding Timescale and the Cluster Mass.---}
To determine the time for the PBHs to collect within $r_{\mathrm{vir}}$, we divide the energy they must lose by the rate $\mathcal{P}_{\mathrm{df}}$ at which dynamical friction removes orbital energy. This gives
\begin{align}
	&t_{\mathrm{col}}
		\simeq
			\frac{\Delta E_{\mathrm{sink}}}{\mathcal{P}_{\mathrm{df}}}
	\notag\\
		&=
			\frac{\eta}{2D(x_{\mathrm{cl}})\,\chi\ln\Lambda}
			\left(
				\frac{M_{0}}{f_{\mathrm{PBH}}m_{\mathrm{PBH}}}
			\right)
			\frac{g(x_{\mathrm{cl}})}{f(x_{\mathrm{cl}})}
			\frac{1}{\sqrt{4\pi G\rho_{\mathrm{s}}}}\,,
	\label{eq:collection-time}
\end{align}
where $\ln\Lambda \simeq 15$ is the Coulomb logarithm. In an isotropic NFW cusp the fraction of the light component moving more slowly than a typical heavy PBH is $\chi \simeq 0.2$~\cite{Petts2016}. To obtain $\mathcal{P}_{\mathrm{df}}$, we sum the Chandrasekhar drag power over the $N_{\mathrm{cl}} = M_{\mathrm{cl}}/m_{\mathrm{PBH}}$ PBHs, weighting each shell by the number of PBHs it initially contains. For $x_{\mathrm{cl}} \ll 1$, this gives $D(x_{\mathrm{cl}}) \simeq 4\sqrt{2}\,(1 - f_{\mathrm{PBH}})\,x_{\mathrm{cl}}^{-3/2}$ (see End Matter). The divergence of $t_{\mathrm{col}}$ as $f_{\mathrm{PBH}} \rightarrow 1$ is readily understood, since in this limit there is no light component left to exert a drag.

We add to this the time $t_{\mathrm{ra}}$ required for runaway mergers, so that
\begin{align}
	t_{\mathrm{seed}}
		=
			t_{\mathrm{col}} + t_{\mathrm{ra}}\,,
\end{align}
where $t_{\mathrm{ra}} \lesssim 0.2/( n_{\mathrm{cl}}\mathcal{K}_{00} )$~\cite{Zhang:2025tgm, Zhang:2026vjk}. We conservatively use the mean number density $n_{\mathrm{cl}} = 3N_{\mathrm{cl}}/(4\pi r_{\mathrm{vir}}^{3})$, with $M_{\mathrm{cl}}$ and $r_{\mathrm{vir}}$ given by Eqs.~\eqref{eq:mass} and \eqref{eq:radius}. For equal-mass PBHs with a Maxwellian velocity distribution the velocity-averaged merger rate coefficient is
\begin{align}
	\mathcal{K}_{00}
		=
			\mathcal{C}
			\left(
				\frac{G^{2}}{c^{3}}
			\right)
			m_{\mathrm{PBH}}^{2}
			\left(
				\frac{v_{0}}{c}
			\right)^{-11/7},
\end{align}
where $\mathcal{C} \simeq 52$ and $v_{0} = v_{\mathrm{vir}} = \sqrt{GM_{\mathrm{cl}}/r_{\mathrm{vir}}}$ is the root-mean-square velocity for $\alpha = 2$.

One might expect that the more PBHs there are, the sooner a massive seed will form. Suppose, however, that we double $f_{\mathrm{PBH}}$ in a given halo, keeping $r_{\mathrm{cl}}$ and $\eta$ fixed. Equations~\eqref{eq:mass} and \eqref{eq:radius} then imply that the cluster has twice the mass but four times the radius. For a given PBH mass, the mean number density therefore falls by a factor of $32$. More generally, $n_{\mathrm{cl}} \propto f_{\mathrm{PBH}}^{-5}$ and $v_{\mathrm{vir}} \propto f_{\mathrm{PBH}}^{-1/2}$. The resulting estimate for the runaway time scales as $t_{\mathrm{ra}} \propto f_{\mathrm{PBH}}^{59/14}$, whereas $t_{\mathrm{col}} \propto [ f_{\mathrm{PBH}}( 1 - f_{\mathrm{PBH}} ) ]^{-1}$.

In Fig.~\ref{fig:timescales} (upper panel), the dashed curves show these two times for $\eta = 1$. We take $m_{\mathrm{PBH}} = 30\,\Msun$ and $r_{\mathrm{cl}} = 0.01\,r_{\mathrm{s}}$ in a halo of mass $M_{200} = 10^{10}\,\Msun$ and concentration $c_{200} = 15$ forming at $z_{\mathrm{form}} = 20$. However, the PBHs may start merging well before they have transferred all the available energy to the lighter component. For the solid blue curve of the seeding time $t_{\rm seed}(\eta)$, we therefore choose $\eta$ whenever $t_{\mathrm{col}}(\eta) = t_{\mathrm{ra}}(\eta)$ is possible with $\eta \leq 1$. Otherwise we set $\eta = 1$.

For $f_{\mathrm{PBH}} = 0.01$, for instance, the two times are each about $59\,{\rm Myr}$, giving $t_{\mathrm{seed}} \approx 118\,{\rm Myr}$. In this halo the two times become equal at $\eta = 1$ for $f_{\mathrm{PBH}} \simeq 0.062$. For larger fractions in the range of interest, even the most compact cluster allowed by our energy estimate takes longer to merge than to assemble. This is because less available binding energy from the light background can be converted into the cluster if the PBH fraction is larger. At $f_{\mathrm{PBH}} = 0.1$, the PBHs take only $123\,{\rm Myr}$ to collect, whereas the subsequent mergers take some $1.43\,{\rm Gyr}$.

Requiring $t_{\mathrm{seed}} < 1\,{\rm Gyr}$ for $f_{\mathrm{PBH}} = 0.1$, we find $M_{\mathrm{cl}} = f_{\mathrm{PBH}}M({<}r_{\mathrm{cl}}) \sim 10^{3}\,\Msun$ in a $10^{7}\,\Msun$ halo and $\sim 10^{5}\,\Msun$ in a $10^{12}\,\Msun$ halo. The corresponding values of $r_{\mathrm{cl}}/r_{\mathrm{s}}$ decrease from order $10^{-1}$ to order $10^{-3}$ (see End Matter). The lighter haloes are much more abundant but yield less massive clusters. For $r_{\mathrm{cl}} \lesssim 0.1\,r_{\mathrm{s}}$ in the haloes considered here, we typically require $f_{\mathrm{PBH}} \gtrsim 10^{-3}$ to collect an appreciable number of PBHs.\footnote{The survival of wide binaries in ultra-faint dwarf galaxies constrains the heavy PBH fraction~\cite{Olea-Romacho:2026pgn}.} At fixed $x_{\mathrm{cl}}$, the fraction of the halo mass enclosed, $M({<}r_{\mathrm{cl}})/M_{200} = f(x_{\mathrm{cl}})/f(c_{200})$, decreases slightly as the concentration increases.\vspace{2mm}

\begin{figure}[tbp]
	\centering
	\includegraphics[width=\columnwidth]{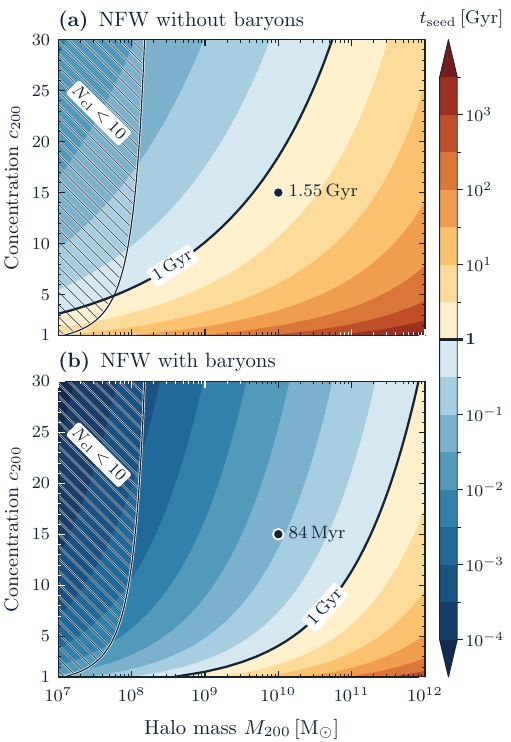}
	\caption{Seeding time as a function of halo mass and concentration at $z_{\mathrm{form}} = 20$, without gas (upper panel) and with gas (lower panel). We take $r_{\mathrm{cl}} = 0.01\,r_{\mathrm{s}}$, $f_{\mathrm{PBH}} = 0.1$ and $m_{\mathrm{PBH}} = 30\,\Msun$. The heavy curve marks $t_{\mathrm{seed}} = 1\,{\rm Gyr}$. Fewer than ten PBHs lie within $r_{\mathrm{cl}}$ in the hatched region.}
	\label{fig:c-M-contour}
\end{figure}

\paragraph*{Baryons and Halo Concentration.---}
For haloes with $M_{200} \lesssim 10^{12}\,\Msun$, infalling gas can cool in less than a free-fall time, almost independently of redshift~\cite{Mo:2023ioo}.\footnote{For gas initially at the virial temperature $T$, a gas fraction $f_{\mathrm{b}}$ and a cooling function $\Lambda(T) \propto T^{-\mu}$, Ref.~\cite{Mo:2023ioo} gives $t_{\mathrm{cool}}/t_{\mathrm{ff}} \propto f_{\mathrm{b}}^{-1}M_{200}^{2(1 + \mu)/3}\bar{\rho}^{(2\mu - 1)/6}$. For $\mu \sim 0.5$, the dependence on the mean halo density $\bar{\rho}$ drops out.} As the gas contracts, it deepens the potential well and can radiate away the energy deposited by the sinking PBHs. In star-forming galaxies, dynamical friction against the gas can itself drive PBHs and stellar remnants towards the centre~\cite{Boco:2021zso}.

Following the hydrodynamical simulations of Ref.~\cite{Wise:2007bf}, we take $\rho_{\mathrm{b}}(r) = \rho_{\mathrm{b,s}}(r/r_{\mathrm{s}})^{-12/5}$. For $\rho_{\mathrm{b,s}} = 0.06\,\rho_{\mathrm{s}}$, the enclosed gas mass is $M_{\mathrm{b}}(r) = 0.1\,M_{0}(r/r_{\mathrm{s}})^{3/5}$. We truncate the profile at $r_{\mathrm{b}} = 4.5\,\lambda\,r_{200} = 4.5\,\lambda\,c_{200}\,r_{\mathrm{s}}$, where $\lambda$ is the halo spin parameter~\cite{Dayal:2025aiv}. This normalisation gives a gas fraction $M_{\mathrm{b}}(r_{\mathrm{b}})/M_{200}$ of order the cosmic baryon fraction $f_{\mathrm{b}} = \Omega_{\mathrm{b}}/\Omega_{\mathrm{M}} \simeq 0.16$. Its precise value depends on both $c_{200}$ and $\lambda$.

We assume that the gas remains bound as the lighter dark matter is displaced. We therefore subtract the self-binding energy of the gas from the total binding energy, retaining the interaction energy of the gas and dark matter. In Eqs.~\eqref{eq:radius} and \eqref{eq:collection-time} this amounts to replacing $g(x_{\mathrm{cl}})$ by $g_{\mathrm{tot}}(x_{\mathrm{cl}})$. We also include the drag exerted by the gas by replacing $D(x_{\mathrm{cl}})$ by $D_{\mathrm{tot}}(x_{\mathrm{cl}})$ (see End Matter). Since the gas can radiate energy during the assembly, the energy dissipated can exceed our initial estimate of the binding energy, thus $\eta$ is no longer bounded by unity.

Figure~\ref{fig:timescales} (lower panel) demonstrates the impact of the power-law baryonic potential. At $f_{\mathrm{PBH}} = 0.01$ the inclusion of gas reduces the seeding time from $118$ to about $20\,{\rm Myr}$. At $f_{\mathrm{PBH}} = 0.1$ the reduction is much greater, from $1.55\,{\rm Gyr}$ to $84.3\,{\rm Myr}$. This is due to the gas drag even as $f_{\mathrm{PBH}}$ approaches unity. The shaded region illustrates the effect of a less concentrated gas distribution. If the gas fragments and forms stars, we may overestimate the drag and hence underestimate the seeding time. If the gas takes longer to cool than the PBHs take to sink, we must also allow for the possibility that some of it is expelled. The relatively high concentration adopted here, $c_{200} = 15$, is also crucial. At fixed $M_{200}$, $z_{\mathrm{form}}$ and $x_{\mathrm{cl}}$, the concentration dependence of Eq.~\eqref{eq:collection-time} enters through $1/\sqrt{\rho_{\mathrm{s}}} \propto c_{200}^{-3/2}[ f(c_{200}) ]^{-1/2}$.

Figure~\ref{fig:c-M-contour} shows the seeding time for halo masses between $10^{7}$ and $10^{12}\,\Msun$. Even in the absence of gas, PBHs in haloes of $10^{9}\textup{--}10^{10}\,\Msun$ with $c_{200} \sim 10$--$20$ can form clusters of order $10^{4}\,\Msun$ and undergo runaway mergers within $1\,{\rm Gyr}$. In cosmological simulations such haloes account for only $0.1\textup{--}1\,\%$ of the population at high redshift~\cite{Wang:2019ftp, Yung:2023sib}. With gas, even less concentrated haloes in this mass range can form seeds within $1\,{\rm Gyr}$. In more massive haloes, up to $10^{11}\textup{--}10^{12}\,\Msun$, the cluster mass can reach $\sim 10^{5}\,\Msun$.

The compactness of LRDs impose a further constraint. Confining the gas to $r_{\mathrm{b}} \lesssim 220\,{\rm pc}$ requires a spin parameter $\lambda \lesssim 0.0153$. At most about $1\,\%$ of haloes have such low spins~\cite{Pacucci:2025tyl}. Since spin and concentration may be correlated, we need their joint distribution at high redshift to estimate how many haloes satisfy both conditions.

Whether the cluster retains its merger remnants depends on the combined gravitational potential of the halo, gas and cluster. Gas expulsion and binary heating can both oppose contraction. In small PBH clusters, the heat released as binaries harden can increase the velocity dispersion and thereby suppress gravitational-wave capture~\cite{Korol:2019jud}. The subsequent growth of the central black hole also depends on the gas supply~\cite{Zhang:2026fhn}.
\vspace{2mm}

\paragraph*{Seeds for the JWST Populations.---}
In our model the PBHs begin to sink when the halo forms. The redshift $z_{\mathrm{seed}}$ at which they have merged is therefore given by $t(z_{\mathrm{seed}}) = t(z_{\mathrm{form}}) + t_{\mathrm{seed}}$. A black hole of mass $M_{\mathrm{seed}}$ at this redshift grows by accretion according to
\begin{equation}
	M_{\bullet}(z)
		=
			M_{\mathrm{seed}}\,\exp\!
			\left[
				\frac{1 - \epsilon}{\epsilon}\,
				\frac{\bar{\lambda}_{\mathrm{Edd}}[t(z) - t(z_{\mathrm{seed}})]}{t_{\mathrm{E}}}
			\right],
	\label{eq:growth}
\end{equation}
where $t_{\mathrm{E}} \approx 450\,{\rm Myr}$, $\epsilon$ is the radiative efficiency and $\bar{\lambda}_{\mathrm{Edd}}$ is the Eddington ratio averaged over the entire interval, including periods of inactivity. For $\epsilon = 0.1$ the $e$-folding time is $\simeq (50/\bar{\lambda}_{\mathrm{Edd}})\,{\rm Myr}$.

We take $M_{\mathrm{seed}} \simeq M_{\mathrm{cl}}$ as an optimistic estimate of the mass in mergers. Ejections and losses to gravitational radiation reduce this mass, although some gas may already have been accreted during assembly. To account for the black hole masses inferred for LRDs by mergers alone, the potential well would have to be deep enough to retain successive merger remnants against gravitational-wave recoil. Such haloes are rare at high-$z$ redshift~\cite{DeLuca:2025nao}.

\begin{figure*}[t]
	\includegraphics[width=0.98\textwidth]{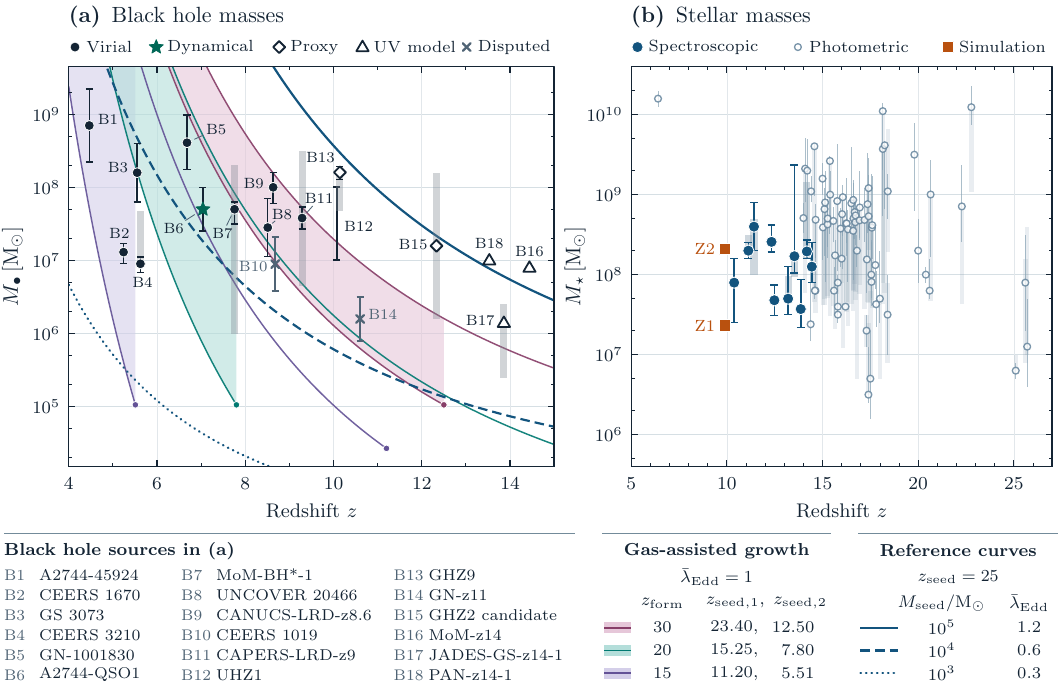}
	\caption{Black hole and stellar masses as functions of redshift. (a) The coloured bands show growth at $\bar{\lambda}_{\mathrm{Edd}} = 1$ and $\epsilon = 0.1$ for seeds of order $10^{4}\,$--$\,10^{5}\,\Msun$ in $10^{10}\,\Msun$ haloes with $c_{200} = 15$ and $\fH = f_{\mathrm{PBH}} = 0.1$. The haloes form at $z_{\mathrm{form}} = 30$, $20$ and $15$. The key gives the corresponding seed formation redshifts for the two collection radii in Table~\ref{tab:seeding-timescales}. For comparison, the dotted, dashed and solid curves start at $z_{\mathrm{seed}} = 25$ with seed masses of $10^{3}$, $10^{4}$ and $10^{5}\,\Msun$ and mean Eddington ratios of $0.3$, $0.6$ and $1.2$, respectively. All redshifts in (a) are spectroscopic. The symbols distinguish different mass estimates and flag disputed identifications. (b) Filled circles indicate spectroscopic redshifts and open circles photometric redshifts. For the latter we omit the redshift uncertainties. Where the stellar mass of a former high-redshift candidate was inferred from a lower-redshift fit, we plot it at that redshift. Pale extensions show alternative estimates and systematic uncertainties where available. Orange squares show the stellar masses of simulated hosts with the same initial seed mass~\cite{Zhang:2026fhn}.}
	\label{fig:jwst}
\end{figure*}

In Fig.~\ref{fig:jwst}\,(a) we compare these growth histories with black hole masses inferred from broad emission lines~\cite{Labbe45924_2024, KocevskiCEERS2023, UblerGS3073_2023, JuodzbalisDormant2024, Naidu:2025rpo, JonesUNCOVER2026, TripodiCANUCS2025, Taylor:2025ubx}, spatially resolved gas kinematics~\cite{JuodzbalisQSO1_2026} and luminosities at assumed Eddington ratios~\cite{Bogdan:2023ilu, Goulding:2023gqa, NapolitanoGHZ9_2025, Zavala2024GHZ2ALMA, ChavezOrtiz2026GHZ2}. The evidence for an active nucleus remains disputed in CEERS~1019~\cite{CEERSTeam:2023qgy, ZamoraCEERS1019_2025}, UHZ1~\cite{Zou:2026aqy} and GN-z11~\cite{Bunker:2023lzn, Maiolino:2023zdu, AlvarezGNz11_2025, CrespoGNz11_2026, NakaneGNz11_2026, ChenGNz11_2026}. The masses quoted for \mbox{MoM-z14}, \mbox{JADES-GS-z14-1} and \mbox{PAN-z14-1} (B16--B18) assume that accretion powers part or all of the observed ultraviolet continuum~\cite{Fabian:2025get, Wu2025JADES14}.

Figure~\ref{fig:jwst}\,(b) shows stellar masses from fits to the spectral energy distributions of galaxies with spectroscopic redshifts~\cite{Robertson:2022gdk, ArrabalHaro2023Refutation, Hainline2024DeepJADES, DEugenio2024Carbon, Carniani:2024zaf, Helton2025MIRI14, Wu2025JADES14, Naidu:2025xfo, Donnan2026PAN, Zavala2024GHZ2ALMA, ChavezOrtiz2026GHZ2} and of photometric candidates at their proposed high redshifts~\cite{Yan:2022sxd, Harikane:2022rqt, Fujimoto:2022aco, Casey2024COSMOS, Robertson:2023nyv, Perez-Gonzalez:2025bqr, Gandolfi2026CEERS}. For EPOCHS we use the catalogue fits at fixed photometric redshift~\cite{Conselice:2024yls, Harvey2025EPOCHS}.

The comoving abundance of $10^{10}\,\Msun$ haloes rises from $\d n/\d\ln M_{200} \sim 10^{-9}\,{\rm cMpc^{-3}}$ at $z_{\mathrm{form}} = 20$ to $\sim 10^{-3}\,{\rm cMpc^{-3}}$ at $z_{\mathrm{form}} = 10$~\cite{Nusser:2024bcw, Yung:2025ttv, Zheng:2026gas}. With gas, such haloes can in principle produce seeds of order $10^{4}$--$10^{5}\,\Msun$. Accretion can then account for many of the masses in Fig.~\ref{fig:jwst}\,(a). Some of the earliest sources, however, would require earlier or more massive seeds, or more rapid accretion. The earlier the seed is required, the rarer its host halo. At $z_{\rm form} = 30$, $10^{10}\,\Msun$ haloes may be improbable in the standard model, whereas the seeds might be built up from smaller haloes hierarchically.

To cover the full UHZ1 interval, inverting Eq.~\eqref{eq:growth} at $\bar{\lambda}_{\rm Edd} = 1$, we find $M_{\mathrm{seed}} \sim 10^{5}\,\Msun$ for $z_{\mathrm{seed}} \sim 20$--$30$, increasing to $\sim 10^{6}\,\Msun$ if the seed forms as late as $z_{\mathrm{seed}} = 18$. Of the central mass estimates, GHZ9 requires the most massive seed. The still earlier GHZ2 candidate would require $1.8\times10^{5}\,\Msun$ at $z_{\mathrm{seed}} = 25$. In our example this would require $10^{10}\,\Msun$ haloes at $z_{\mathrm{form}} \sim 25$--$30$, where their predicted abundance is negligible. If the heavy PBHs were initially more abundant near the halo centre, $\fH \gtrsim f_{\mathrm{PBH}} = 0.1$, more mass would be available for seeding in $10^{10}\,\Msun$ haloes forming at $z_{\mathrm{form}} \sim 10$--$20$~\cite{Su:2023jno, Zhang:2026uum}.

Even if the PBHs are initially uncorrelated, haloes can form through the seed effect of individual PBHs or the growth of Poisson fluctuations in their number density~\mbox{\cite{Carr:2018rid, Carr:2026gwf}}. Both effects have been studied in cosmological \mbox{$N$-body} simulations~\cite{Inman:2019wvr}. A compact cluster of PBHs can itself seed a protogalaxy~\cite{Dokuchaev:2008hz}.

The stellar masses in Fig.~\ref{fig:jwst}\,(b) give an independent lower limit on the halo mass. If a fraction $\epsilon_{\star}$ of the baryons is converted into stars, a galaxy retaining a stellar mass $M_{\star,\mathrm{ret}}$ requires $M_{200} \geq M_{\star,\mathrm{ret}}/(f_{\mathrm{b}}\epsilon_{\star})$. For $f_{\mathrm{b}} \simeq 0.16$ and $\epsilon_{\star} = 0.1$--$0.3$, the corresponding halo masses are of order $10^{9}$--$10^{11}\,\Msun$, implying the distinct galaxy-scale reservoir.

In the simulations of Refs.~\cite{Zhang:2025asq, Zhang:2025oyl, Zhang:2026fhn}, galaxies supplied with little gas remain faint and metal-poor. Sustained inflow can feed the black hole and build up a compact stellar system, which may pass through an LRD phase before becoming more extended. In one particular example, the stellar mass increases from $1.31\times10^{6}$ to $9.88\times10^{7}\,\Msun$ between $z = 8.35$ and $z = 4.11$, while the black hole mass increases only from $1.36\times10^{7}$ to $1.90\times10^{7}\,\Msun$. The galaxy therefore changes substantially without requiring a different seeding mechanism.
\vspace{2mm}

\paragraph*{Discussion \& Conclusions.---}
In this work, we have presented a dynamical route from small primordial black holes to massive seeds for the first galaxies. A subdominant population of heavy PBHs loses orbital energy to a much lighter dark matter background and collects into a central subsystem, where sufficiently rapid mergers can build a massive black hole. Our analytic energy-transfer model connects the collected mass, cluster compactness and assembly time, identifying the conditions under which this process can operate. The final seed is assembled from smaller constituents, removing the need for enhanced primordial power on the scale corresponding to its mass, where CMB $\mu$-distortion constraints can be particularly restrictive. A smaller heavy PBH fraction favours more compact clusters, whereas a larger fraction supplies more mass but can delay runaway mergers. Gas cooling can substantially accelerate seed formation by deepening the central potential and dissipating energy.

The initial clustering of PBHs depends on the statistics of the rare peaks from which they form~\cite{Choi:2025eqn}. For Gau{\ss}ian fluctuations, the initial PBH distribution can be nearly Poissonian on scales relevant to clustering~\cite{Ali-Haimoud:2018dau}. Local non-Gau{\ss}ianity, however, allows long-wavelength perturbations to modulate the amplitude of short-wavelength fluctuations, so that PBHs may be locally abundant even if their cosmic mean density is small~\cite{Young:2019gfc}. If the initial clustering is sufficiently strong, a group of light PBHs may itself collapse into a much heavier black hole~\cite{DeLuca:2022bjs}.

For an extended PBH mass function, such as the {\it Thermal History} scenario~\cite{Carr:2019kxo}, mass segregation after halo formation preferentially brings the heavier PBHs to the centre~\cite{Delos:2024poq}. Stellar-mass PBHs associated with the QCD transition may also contribute to the mergers observed by LIGO--Virgo--KAGRA~\cite{Musco:2023dak, Magaraggia:2026ngp}. Further mergers may occur in surviving clusters and amongst PBHs concentrated around the central black hole~\cite{Feng:2024obn}. In this connection, \mbox{Garc{\'\i}a-Bellido}~\cite{Garcia-Bellido:2026wig} has recently studied the gravitational-wave signal from stellar-mass PBHs embedded in dense gas around an intermediate-mass PBH in an LRD.

Even for the same initial seed mass, the black hole may grow rapidly in a faint host or a substantial stellar population may form around it, depending on how the infalling gas is shared between accretion and star formation~\cite{Zhang:2025asq, Zhang:2025oyl, Zhang:2026fhn}. The very different ratios of black hole to stellar mass inferred for some JWST sources need not, therefore, imply different origins for their seeds. To predict the abundance of such systems, we would need to follow the supply of gas, the effects of feedback and the retention of merger remnants in haloes spanning the relevant range of concentrations and spins. A particularly intriguing question is whether a single population of stellar-mass PBHs can account for both the abundance of massive black holes at high redshift and an appreciable fraction of the mergers detected by LIGO--Virgo--KAGRA.

\bigskip
\section{Acknowledgements}
W.-X.F.~was supported in part by funding from the Natural Sciences and Engineering Research Council (NSERC) of Canada through the Arthur B.~McDonald Canadian Astroparticle Physics Research Institute, Tsinghua's Shuimu Scholar Fellowship, and the China Postdoctoral Science Foundation under Grant No.~2024M761594.

\makeatletter
\immediate\write\@auxout{\string\citation{apsrev42Control}}
\let\bibinfo@X@title\textit
\g@addto@macro\bibpreamble{\setlength{\@rightskip}{0pt plus .45em}}
\makeatother
\bibliographystyle{apsrev4-2-inspire}
\bibliography{pbhdf}

\appendix

\section{End Matter}
\paragraph*{Collection Timescales with and without Baryons.---}
In the local Chandrasekhar approximation a PBH of mass $m_{\mathrm{PBH}}$ moving at speed $v$ through the light component suffers a deceleration of magnitude
\begin{equation}
	a_{\mathrm{df}}
		=
			\frac{4\pi G^{2}m_{\mathrm{PBH}}\rho_{\mathrm{L}}\ln\Lambda}{v^{2}}\chi\,,
	\label{eq:df-magnitude}
\end{equation}
where $\rho_{\mathrm{L}}(r)$ is the density of the light component, $\ln\Lambda$ is the Coulomb logarithm and $\chi$ is the fraction of background particles with speeds below $v$. The drag force has magnitude $F_{\mathrm{df}} = m_{\mathrm{PBH}}a_{\mathrm{df}}$, so the PBH loses orbital energy at a rate $\mathcal{P}_{1}(r) = v(r)F_{\mathrm{df}}(r)$.

If the heavy PBHs initially trace the NFW profile, we obtain the total power lost by the $N_{\mathrm{cl}} = M_{\mathrm{cl}}/m_{\mathrm{PBH}}$ PBHs by integrating over their number density $n_{\mathrm{H}}(r)$,
\begin{align}
	\mathcal{P}_{\mathrm{df}}
		&\equiv
			\int_{0}^{r_{\mathrm{cl}}}\d r\;4\pi r^{2}n_{\mathrm{H}}(r)\mathcal{P}_{1}(r)
	\notag\\
		&=
			4\pi G^{2}m_{\mathrm{PBH}}^{2}\chi\ln\Lambda
			\int_{0}^{r_{\mathrm{cl}}}\d r\;\frac{\rho_{\mathrm{L}}(r)\,n_{\mathrm{H}}(r)}{v(r)}4\pi r^{2}\,,
	\label{eq:df-power}
\end{align}
where $\rho_{\mathrm{L}}(r) = (1 - f_{\mathrm{PBH}})\rho_{\mathrm{NFW}}(r)$. We adopt $\chi \simeq 0.2$ in the NFW cusp and take the characteristic PBH speed to be
\begin{align}
	v(r)
		\simeq
			\sqrt{\frac{GM({<}r)}{r}}\,,
\end{align}
with $M({<}r) = 4\pi\rho_{\mathrm{s}}r_{\mathrm{s}}^{3}f(r/r_{\mathrm{s}})$. We use the circular speed as the typical speed without requiring strictly circular
orbits.

The normalised initial PBH number distribution within $x_{\mathrm{cl}} = r_{\mathrm{cl}}/r_{\mathrm{s}}$ is
\begin{align}
	p_{\mathrm{N}}(x)
		&\equiv
			\frac{1}{N_{\mathrm{cl}}}\frac{\d N}{\d x}
		=
			\frac{x}{f(x_{\mathrm{cl}})(1 + x)^{2}}
\end{align}
with $f(x) = \ln(1 + x) - x/(1 + x)$. In terms of this distribution the total power is
\begin{align}
	\mathcal{P}_{\mathrm{df}}
		&=
			N_{\mathrm{cl}}\int_{0}^{x_{\mathrm{cl}}}\d x\;p_{\mathrm{N}}(x)\mathcal{P}_{1}(x)
	\notag\\
		&=
			D(x_{\mathrm{cl}})
			\left(
				\frac{Gm_{\mathrm{PBH}}M_{\mathrm{cl}}}{r_{\mathrm{s}}}
			\right)
			\chi\ln\Lambda\sqrt{4\pi G\rho_{\mathrm{s}}}\,,
	\label{eq:df-power-avg}
\end{align}
where the number-weighted coefficient is
\begin{align}
	D(x_{\mathrm{cl}})
		&\equiv
			\frac{1 - f_{\mathrm{PBH}}}{f(x_{\mathrm{cl}})}
			\int_{0}^{x_{\mathrm{cl}}}\d x\;\frac{x^{1/2}}{f^{1/2}(x)(1 + x)^{4}}
	\notag\\
		&\simeq
			4\sqrt{2}\,(1 - f_{\mathrm{PBH}})x_{\mathrm{cl}}^{-3/2}
			\quad (x_{\mathrm{cl}} \ll 1)\,.
	\label{eq:D-N}
\end{align}

Setting $\eta = 1$ in Eq.~\eqref{eq:radius} and substituting for $r_{\mathrm{vir}}$ in $K_{\mathrm{cl}} = GM_{\mathrm{cl}}^{2}/(2r_{\mathrm{vir}})$, we obtain an upper bound on the collection time,
\begin{align}
	&t_{\mathrm{col}}
		\lesssim
			\frac{K_{\mathrm{cl}}}{\mathcal{P}_{\mathrm{df}}}
	\notag\\
		&=
			\frac{1}{2D(x_{\mathrm{cl}})\,\chi\ln\Lambda}
			\left(
				\frac{M_{0}}{f_{\mathrm{PBH}}m_{\mathrm{PBH}}}
			\right)
			\frac{g(x_{\mathrm{cl}})}{f(x_{\mathrm{cl}})}
			\frac{1}{\sqrt{4\pi G\rho_{\mathrm{s}}}}\,.
	\label{eq:tcol}
\end{align}

For the gas near the halo centre we assume a power-law density profile,
\begin{align}
	\rho_{\mathrm{b}}(r)
		=
			\rho_{\mathrm{b,s}}
			\left(
				\frac{r}{r_{\mathrm{s}}}
			\right)^{-\gamma},
	\label{eq:baryon-profile}
\end{align}
with enclosed mass
\begin{align}
	M_{\mathrm{b}}({<}r)
		=
			\frac{bM_{0}}{3 - \gamma}
			\left(
				\frac{r}{r_{\mathrm{s}}}
			\right)^{3 - \gamma},
	\label{eq:baryon-mass}
\end{align}
where $b = \rho_{\mathrm{b,s}}/\rho_{\mathrm{s}}$, $M_{0} = 4\pi\rho_{\mathrm{s}}r_{\mathrm{s}}^{3}$, and $\gamma < 3$. The total enclosed gravitational mass becomes
\begin{align}
	M_{\mathrm{tot}}({<}r)
		=
			M_{0}
			\left[
				f(x) + \frac{b}{3 - \gamma}x^{3 - \gamma}
			\right].
	\label{eq:total-mass}
\end{align}

We include the self-gravity of the dark matter and its interaction with the gas. Subtracting the self-binding energy of the gas gives
\begin{align}
	K_{\mathrm{tot}}({<}r)
		=
			2\pi G\int_{0}^{r}\d r'\;
			\Big[
				&M_{\mathrm{tot}}(r')\rho_{\mathrm{tot}}(r')
				\notag\\
				&{}- M_{\mathrm{b}}(r')\rho_{\mathrm{b}}(r')
			\Big]r'\,,
\end{align}
where $\rho_{\mathrm{tot}} = \rho_{\mathrm{NFW}} + \rho_{\mathrm{b}}$. We can therefore write
\begin{align}
	K_{\mathrm{tot}}({<}r_{\mathrm{cl}})
		=
			\frac{GM_{0}^{2}}{2r_{\mathrm{s}}}
			g_{\mathrm{tot}}(x_{\mathrm{cl}},b,\gamma)\,,
	\label{eq:Ktot}
\end{align}
with
\begin{align}
	g_{\mathrm{tot}}(x_{\mathrm{cl}},b,\gamma)
		\equiv
			\int_{0}^{x_{\mathrm{cl}}}\d x\;
			\bigg[
				&\frac{f(x)}{(1 + x)^{2}} + b\,f(x)x^{1 - \gamma}
				\notag\\
				&{}+ \frac{b}{3 - \gamma}\frac{x^{3 - \gamma}}{(1 + x)^{2}}
			\bigg]\,.
	\label{eq:gtot}
\end{align}
In the absence of gas, $g_{\mathrm{tot}}(x,0,\gamma) = g(x) = 1/2 - \ln(1 + x)/(1 + x) - [2(1 + x)^{2}]^{-1}$. In subtracting the self-binding energy of the gas we have assumed that it remains bound and radiates the energy deposited by the PBHs. Efficient cooling alone does not ensure this. If the gas expands or escapes, we must also account for its self-binding energy.

The gas also contributes to the drag. Using the same factor $\chi\ln\Lambda$ for the gas and the light dark matter, we replace $\rho_{\mathrm{L}} \to \rho_{\mathrm{L}} + \rho_{\mathrm{b}}$ and evaluate the circular speed in the combined potential. This gives
\begin{align}
	&D(x_{\mathrm{cl}})
		\to
			D_{\mathrm{tot}}(x_{\mathrm{cl}},b,\gamma)
	\notag\\
		&=
			\frac{1}{f(x_{\mathrm{cl}})}
			\int_{x_{\mathrm{min}}}^{x_{\mathrm{cl}}}\d x\;
			\frac{
				\displaystyle
				\frac{(1 - f_{\mathrm{PBH}})x^{1/2}}{(1 + x)^{4}}
				+ \frac{b\,x^{3/2 - \gamma}}{(1 + x)^{2}}
			}{
				\displaystyle
				\left[
					f(x) + \frac{b}{3 - \gamma}x^{3 - \gamma}
				\right]^{1/2}
			}\,.
	\label{eq:Dtot}
\end{align}
For $b = 0$ and $x_{\mathrm{min}} = 0$ we recover $D(x_{\mathrm{cl}})$. In a gas-dominated cusp the integral diverges at the origin for $\gamma \geq 2$, so we take $x_{\mathrm{min}} = 10^{-4}$ in the calculations with gas. Our use of a common value of $\chi\ln\Lambda$ is an approximation. The drag exerted by the gas depends on the Mach number of the PBH and hence on both its speed relative to the gas and the local sound speed~\cite{Ostriker:1998fa}.

\begin{figure}[tbp]
	\includegraphics[width=\columnwidth]{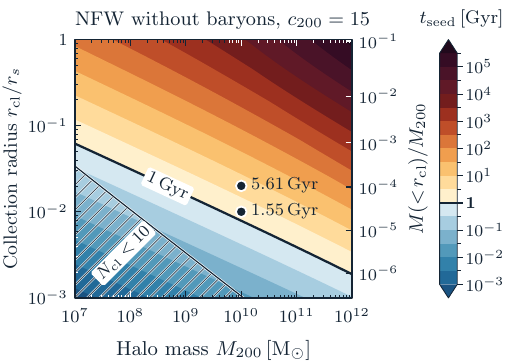}
	\caption{Seeding time $t_{\mathrm{seed}} = t_{\mathrm{col}} + t_{\mathrm{ra}}$ in NFW haloes without gas at $z_{\mathrm{form}} = 20$, for $c_{200} = 15$, $f_{\mathrm{PBH}} = 0.1$ and $m_{\mathrm{PBH}} = 30\,\Msun$. The left and right axes give the collection radius in units of $r_{\mathrm{s}}$ and the corresponding fraction of the halo mass. The hatched region contains fewer than ten PBHs within $r_{\mathrm{cl}}$.}
	\label{fig:ccl-M}
\end{figure}

\paragraph*{Seeding Timescales for Various Collection Radii.---}
The continuum approximation in Eq.~\eqref{eq:collection-time} breaks down if there are too few PBHs within $r_{\mathrm{cl}}$. We require $N_{\mathrm{cl}} \gtrsim 10$, as indicated in Fig.~\ref{fig:ccl-M}. For complete retention this amounts to requiring a heavy PBH fraction $f_{\mathrm{PBH}} \gtrsim 10\,m_{\mathrm{PBH}}/M({<}r_{\mathrm{cl}})$.

The $1\,{\rm Gyr}$ contour in Fig.~\ref{fig:ccl-M} gives the largest radius from which PBHs can be collected and undergo runaway mergers within this time. For $f_{\mathrm{PBH}} = 0.1$, the corresponding cluster mass increases from $\sim 10^{3}\,\Msun$ in a $10^{7}\,\Msun$ halo to $\sim 10^{5}\,\Msun$ in a $10^{12}\,\Msun$ halo. If instead $f_{\mathrm{PBH}} \sim 10^{-3}$, we expect only about one $30\,\Msun$ PBH within the collection radius of the lighter halo. In this case it makes sense to ask how long a single PBH takes to sink to the centre. We consider this question below for a circular orbit.

\begin{table}[b]
	\caption{Cluster masses and seeding times with and without gas for a halo of mass $M_{200} = 10^{10}\,\Msun$ and concentration $c_{200} = 15$. We take $f_{\mathrm{PBH}} = 0.1$ and $m_{\mathrm{PBH}} = 30\,\Msun$.}
	\label{tab:seeding-timescales}
	\begin{ruledtabular}
		\begin{tabular}{cccrr}
			$z_{\mathrm{form}}$ & $x_{\mathrm{cl}}$ & $M_{\mathrm{cl}}\,[\mathrm{M}_{\odot}]$ & \multicolumn{2}{c}{$t_{\mathrm{seed}}\,[{\rm Myr}]$} \\
			& & & NFW & NFW+gas \\
			\hline
			10 & 0.01 & $2.69\times10^{4}$ & 6300 & 257 \\
			10 & 0.02 & $1.06\times10^{5}$ & 22393 & 1467 \\
 			15 & 0.01 & $2.69\times10^{4}$ & 2793 & 135 \\
			15 & 0.02 & $1.06\times10^{5}$ & 10017 & 770 \\
			20 & 0.01 & $2.69\times10^{4}$ & 1552 & 84 \\
			20 & 0.02 & $1.06\times10^{5}$ & 5608 & 482 \\
			30 & 0.01 & $2.69\times10^{4}$ & 672 & 43 \\
			30 & 0.02 & $1.06\times10^{5}$ & 2460 & 246 \\
		\end{tabular}
	\end{ruledtabular}
\end{table}

Doubling the collection radius from $0.01\,r_{\mathrm{s}}$ to $0.02\,r_{\mathrm{s}}$ almost quadruples the cluster mass (Table~\ref{tab:seeding-timescales}). At $z_{\mathrm{form}} = 20$, for example, this increases the seeding time in the presence of gas from $84$ to $482\,{\rm Myr}$. For the growth histories in Fig.~\ref{fig:jwst}\,(a) we use the results with gas at $z_{\mathrm{form}} = 15$, $20$ and $30$.

\paragraph{Circular Orbits in a Fixed Background.---}
Consider a PBH spiralling in from $r_{\mathrm{cl}}$ to $r_{\mathrm{f}}$ on a succession of circular orbits in a slowly varying spherical potential. With $v^{2} = v_{\mathrm{c}}^{2} = GM({<}r)/r$, Eq.~\eqref{eq:df-magnitude} gives an inspiral time
\begin{align}
	T
		=
			\int_{r_{\mathrm{f}}}^{r_{\mathrm{cl}}}\frac{\d r}{r}\;
			\frac{v_{\mathrm{c}}^{3}(1 + q)}{8\pi G^{2}m_{\mathrm{PBH}}\,\rho_{\mathrm{L}}\,\chi\ln\Lambda}\,,
	\label{eq:circular-df-time}
\end{align}
where $q = \d\ln M/\d\ln r$. In the NFW cusp, $M_{\mathrm{cl}} = f_{\mathrm{PBH}}M({<}r_{\mathrm{cl}}) \simeq 2\pi f_{\mathrm{PBH}}\rho_{\mathrm{s}}r_{\mathrm{s}}\,r_{\mathrm{cl}}^{2}$. For $r_{\mathrm{f}} \ll r_{\mathrm{cl}}$ the integral gives
\begin{align}
	T
		=
			\frac{3\sqrt{2\pi}}{10}
			\frac{\sqrt{\rho_{\mathrm{s}}r_{\mathrm{s}}/G}\,r_{\mathrm{cl}}^{5/2}}{\chi\ln\Lambda\,m_{\mathrm{PBH}}(1 - f_{\mathrm{PBH}})}\,.
\end{align}
We can compare this with the collection time, for which we made no assumption of circular orbits. Setting $\eta = 1$ in Eq.~\eqref{eq:collection-time} gives
\begin{align}
	t_{\mathrm{col}}
		\lesssim
			\frac{\sqrt{2\pi}}{24}
			\frac{\sqrt{\rho_{\mathrm{s}}r_{\mathrm{s}}/G}\,r_{\mathrm{cl}}^{5/2}}{\chi\ln\Lambda\,m_{\mathrm{PBH}}f_{\mathrm{PBH}}(1 - f_{\mathrm{PBH}})}\,.
\end{align}
The extra factor of $1/f_{\mathrm{PBH}}$ arises because the energy to be transferred is limited by the binding energy of the initial mixture, whereas the number of PBHs available to transfer it is proportional to $f_{\mathrm{PBH}}$. However, in Eq.~\eqref{eq:circular-df-time} we follow a single PBH in a fixed background. The ratio of the upper bound on $t_{\mathrm{col}}$ to $T$ is $5/(36 f_{\mathrm{PBH}})$, so that the deviation is relevant as $t_{\mathrm{col}} \lesssim T$ for $f_{\mathrm{PBH}} \gtrsim 0.139$.

\end{document}